\documentclass[11pt]{article}
\usepackage[a4paper,margin=2.5cm]{geometry}
\usepackage{amsmath,amssymb,amsthm}
\usepackage{mathtools}
\usepackage{enumitem}
\theoremstyle{plain}
\newtheorem{proposition}{Proposition}
\theoremstyle{remark}

\newcommand{\E}{\mathbb{E}}
\newcommand{\ind}{\mathbf{1}}
\newcommand{\PBT}{P_{BT}}
\begin{document}

\title{Backtracking Effects for Same Population Individual Replacement}
\author{Jose M. Pe\~{n}a\\STIMA, IDA, LiU}
\date{}
\maketitle

\begin{abstract}
\noindent
Backtracking direct, indirect and total effects depend on a backtracking conditional distribution that
specifies how the exogenous state of an individual changes \cite{Penna2026}. We study the mixture of the identity and of
a fresh independent draw from the population, with mixing coefficient $s$ \cite{lucas2015}. We study how $s$ enters each effect, and show that the total and direct effects are associational quantities, whereas the
indirect effect additionally involves the counterfactual mediator.
We then extend the analysis in two directions: the backtracking population effects, and the treatment of $s$ as a sensitivity parameter.
\end{abstract}

\section{Motivation}\label{sec:motivation}

Consider a company whose employees' work arrangement (office or home) may affect productivity directly, as well as indirectly through its effect on the time spent collaborating with colleagues, which serves as a mediator. The company wants to know the direct, indirect and total effects on productivity of replacing a fraction
$1-s$ of its workforce with individuals from the same population. Each employee is kept with probability
$s$, and replaced by a new individual drawn from the population with probability $1-s$. The effects of
interest are averages over the replaced employees who meet some condition: for instance, those replaced by
someone who works from home (total effect), or by someone who works from home and collaborates with colleagues
as much as the original employee (direct effect). Backtracking effects make such
questions precise, because the replacement can be represented as a change of the exogenous state of the
unit, together with a condition that selects the pairs of factual and alternative individuals of interest.
We show that, for this choice of change of the exogenous state, the effects have a simple structure.
Since they compare different individuals, the total and direct effects are associational, which suits the question: it
concerns who fills a position, not the response of a given individual to new circumstances.

\section{Preliminaries}\label{sec:preliminaries}

All random variables are discrete. Consider the structural causal model \cite{pearl2009causality}
\[
X=f_X(U_X),\qquad M=f_M(X,U_M),\qquad Y=f_Y(X,M,U_Y),
\]
with binary treatment $X\in\{0,1\}$ (e.g., work arrangement), mediator $M$ (e.g., collaboration with
colleagues), outcome $Y$ (e.g., productivity), and exogenous variables or background circumstances $U=(U_X,U_M,U_Y)\sim P_U$. For a state $u$, let
$X(u)=f_X(u_X)$, $M(u)=f_M(X(u),u_M)$, $Y(u)=f_Y(X(u),M(u),u_Y)$ and $M_x(u)=f_M(x,u_M)$.

Interventional counterfactuals \cite{pearl2009causality} answer a counterfactual question by replacing structural equations. Backtracking counterfactuals \cite{voniigelgen2023backtracking} leave the equations
untouched and explain the counterfactual condition by a change of the exogenous state: given the factual state $U=u$, an alternative state $U'$ is drawn from a
backtracking conditional distribution $\PBT(u'\mid u)$, and the counterfactual outcome is $Y(u')$, computed with the same equations.
We write $(U,U')\sim P_U(u)\PBT(u'\mid u)$.

A backtracking effect compares the factual and counterfactual outcomes of the pairs $(U,U')$ that satisfy a retention event $R(U,U')$:
\begin{equation}\label{eq:effect}
\E[Y(U')-Y(U)\mid R(U,U')]=\frac{N(R)}{D(R)},
\end{equation}
where, with $\ind_{R(u,u')}$ the indicator of $R(u,u')$,
\begin{align*}
N(R)&=\sum_{u,u'}\bigl[Y(u')-Y(u)\bigr]P_U(u)\PBT(u'\mid u)\,\ind_{R(u,u')},\\
D(R)&=\sum_{u,u'}P_U(u)\PBT(u'\mid u)\,\ind_{R(u,u')}=P(R).
\end{align*}
We consider the following events, all concerning units with factual treatment $X(U)=0$:
\begin{align*}
R_D&=\{X(U)=0,\;X(U')=1,\;M(U')=M(U)\} &&\text{(backtracking direct effect, BDE)},\\
R_I&=\{X(U)=0,\;X(U')=0,\;M(U')=M_1(U)\} &&\text{(backtracking indirect effect, BIE)},\\
R_T&=\{X(U)=0,\;X(U')=1\} &&\text{(backtracking total effect, BTE)},\\
R_C&=\{X(U)=0\} &&\text{(backtracking circumstances effect, BCE)}.
\end{align*}
Thus $\mathrm{BDE}=N(R_D)/D(R_D)$, and likewise for the BIE, BTE and BCE.
The first three effects concern the pairs in which the treatment or mediator change as indicated, and the BCE averages over all alternative states of the units with $X(u)=0$.\footnote{Throughout, we assume that the retention sets considered have positive probability, since otherwise the corresponding effect is undefined. This holds, for instance, if $P_U(u)>0$ and $P_{BT}(u'\mid u)>0$ for all $u,u'$, and $f_X(\cdot)$ and $f_M(x,\cdot)$ are onto for each $x$.}

Different choices of $\PBT(u'\mid u)$ encode different ways of changing the exogenous state, i.e., different policies, and yield different effects for the same retention event. Making $\PBT$ an explicit part of the definition thus allows us to compare alternative policies.
In this paper we focus on a particular form of $\PBT$, the stability distribution of the next section, which represents keeping each individual or replacing it by a new one drawn from the population. This form allows us to answer questions such as the one in the motivating example above.

\section{The Stability Backtracking Conditional Distribution}\label{sec:stability}

Let $s\in[0,1)$ and consider
\begin{equation}\label{eq:kernel}
\PBT(u'\mid u)=s\,\ind_{\{u'=u\}}+(1-s)\,P_U(u').
\end{equation}
With probability $s$ the circumstances stay as they are (the individual is kept), and with probability
$1-s$ they are replaced by an independent draw from $P_U$ (the individual is replaced by a new individual
from the same population). This mixture is similar to the one in \cite{lucas2015} for backtracking counterfactual reasoning, where $s$ is called the stability parameter. The difference is that our mixture applies to the joint exogenous state $U$, rather than to each exogenous variable separately with independent kept/replaced decisions. We exclude $s=1$, for the BDE and BTE are then undefined.

Note that, for every $s$, the marginal distribution of $U'$ equals $P_U$, since
\[\sum_u \PBT(u'\mid u)P_U(u)=s\,P_U(u')+(1-s)\,P_U(u')=P_U(u').\]
Hence the distribution~\eqref{eq:kernel} does not change the population
distribution of the circumstances, which is desirable since the factual and counterfactual populations are the same.

Recall the motivating example in Section \ref{sec:motivation}. Let $X=0$ denote working in the office and $X=1$ working from home, and consider the employees with $X(u)=0$ who are replaced. The distribution~\eqref{eq:kernel} allows us to answer the following questions:
\begin{itemize}
\item BTE: what is the effect on productivity of replacing an employee by someone who works from home?
\item BDE: what is the effect of replacing an employee by someone who works from home and collaborates with colleagues as much as the original employee?
\item BIE: what is the effect of replacing an employee by someone who also works in the office but collaborates with colleagues as much as the original employee would have if working from home?
\item BCE: what is the effect of replacing an employee by any individual from the population, regardless of how the replacement works or collaborates?
\end{itemize}

Under distribution~\eqref{eq:kernel}, an individual is kept with probability $s$. A kept individual has $u'=u$ and thus $Y(u')=Y(u)$, so it
contributes nothing to the numerator of the effect~\eqref{eq:effect}. It may nevertheless count among the retained pairs and thus enter the denominator:
this happens if the retention event can hold when $u'=u$. For instance, $R_D$ requires $X(u)=0$ and $X(u')=1$, which is impossible when
$u'=u$, so kept individuals are never retained and the effect does not depend on $s$. In contrast, $R_C$ only requires $X(u)=0$, which holds for every kept individual with $X(u)=0$,
so kept individuals are retained, contribute zero in the numerator but count in the denominator, and thus dilute the average. Whether the retention event can hold for kept individuals therefore determines how the stability parameter $s$ enters.
Write $N_0(R)$ and $D_0(R)$ for $N(R)$ and $D(R)$ at $s=0$, i.e., for $\PBT(u'\mid u)=P_U(u')$, so that the effect at $s=0$ is $N_0(R)/D_0(R)$.

\begin{proposition}\label{pro:s}
Under distribution~\eqref{eq:kernel}, let $\mathrm{BDE}_s$, $\mathrm{BIE}_s$, $\mathrm{BTE}_s$ and $\mathrm{BCE}_s$ denote the effects
for stability $s$. Then
\begin{enumerate}[label=(\alph*)]
\item $\mathrm{BDE}_s=\mathrm{BDE}_0$ and $\mathrm{BTE}_s=\mathrm{BTE}_0$,
\item $\mathrm{BCE}_s=(1-s)\,\mathrm{BCE}_0$,
\item $\mathrm{BIE}_s=(1-s)N_0(R_I)\big/\bigl(sq+(1-s)D_0(R_I)\bigr)$, where $q=P(X=0,\,M_0=M_1)$.
\end{enumerate}
\end{proposition}

\begin{proof}
By distribution \eqref{eq:kernel}, for any function $g(u,u')$,
\[
\sum_{u,u'}g(u,u')P_U(u)\PBT(u'\mid u)=s\sum_u g(u,u)P_U(u)+(1-s)\sum_{u,u'}g(u,u')P_U(u)P_U(u'),
\]
i.e., the expectation of $g$ at stability $s$ is $s$ times its expectation over the kept individuals (the diagonal $u'=u$) plus $(1-s)$ times its expectation at $s=0$.

Let $R$ be a retention event. Apply the previous paragraph to $g(u,u')=[Y(u')-Y(u)]\ind_{R(u,u')}$ for the numerator of an effect. Since $g(u,u)=0$,
\[
N_s(R)=(1-s)\,N_0(R).
\]
Then, apply the previous paragraph to $g(u,u')=\ind_{R(u,u')}$ for the denominator of an effect, and let $\delta(R)=P_U\{u: (u,u)\in R\}$ be the probability that the retention event holds on the diagonal:
\[
D_s(R)=s\,\delta(R)+(1-s)\,D_0(R).
\]
Hence $N_s(R)/D_s(R)=(1-s)N_0(R)\big/\bigl(s\delta(R)+(1-s)D_0(R)\bigr)$.

For case (a), $R=R_D$ and $R=R_T$ require $X(U)=0$ and $X(U')=1$, which is impossible for $U'=U$. Thus $\delta(R)=0$ and $D_s(R)=(1-s)D_0(R)$, so the factor $1-s$ cancels in $N_s(R)/D_s(R)$.
For case (b), $R_C=\{X(U)=0\}$ does not restrict $u'$, so $\delta(R_C)=P(X=0)$ and $D_0(R_C)=P(X=0)$. Then $D_s(R_C)=P(X=0)$ and $\mathrm{BCE}_s=(1-s)N_0(R_C)/P(X=0)=(1-s)\mathrm{BCE}_0$. 
For case (c), on the diagonal, $R_I=\{X(U)=0,\,M(U)=M_1(U)\}=\{X(U)=0,\,M_0(U)=M_1(U)\}$, so $\delta(R_I)=q$.
\end{proof}

Note that $s$ matters only through the kept individuals, i.e., those with $u'=u$. For the BDE and BTE, the kept individuals are never retained, so the average effect among the retained pairs is the same for every $s$. What changes with $s$ is how many pairs are retained: their probability is $(1-s)$ times its value at $s=0$. For the BCE, the kept individuals with $X(u)=0$ are retained, and contribute zero, so the average is proportional to the replaced fraction $1-s$. For the BIE, the kept individuals with $M_0(u)=M_1(u)$ are retained and contribute zero, which dilutes the effect towards $0$ as $s\to 1$.

The previous proposition shows that the effects for any $s$ are determined by the effects at $s=0$ and by $q$. This is why we study $s=0$ next. In particular, we will show that $\mathrm{BDE}_0$, $\mathrm{BTE}_0$ and $\mathrm{BCE}_0$ are associational, as they involve only the observed variables $X$, $M$ and $Y$. In contrast, $\mathrm{BIE}_s$ is not associational, because it involves the (unobserved) counterfactual mediator $M_1$.

\begin{proposition}\label{pro:assoc}
Let $s=0$, and denote $\mu_x(m)=\E[Y\mid X=x,M=m]$ and $\nu(m)=\E[Y\mid X=0,M_1=m]$. Then
\begin{enumerate}[label=(\alph*)]
\item $\mathrm{BTE}=\E[Y\mid X=1]-\E[Y\mid X=0]$,
\item $\mathrm{BDE}=\sum_m w(m)\bigl[\mu_1(m)-\mu_0(m)\bigr]$,
\item $\mathrm{BIE}=\sum_m v(m)\bigl[\mu_0(m)-\nu(m)\bigr]$,
\item $\mathrm{BCE}=\E[Y]-\E[Y\mid X=0]$,
\end{enumerate}
where
\begin{align*}
w(m)&=\frac{P(X=0,M=m)\,P(X=1,M=m)}{\sum_{m'}P(X=0,M=m')\,P(X=1,M=m')},\\
v(m)&=\frac{P(X=0,M_1=m)\,P(X=0,M=m)}{\sum_{m'}P(X=0,M_1=m')\,P(X=0,M=m')}.
\end{align*}
\end{proposition}

\begin{proof}
For $s=0$, $\PBT(u'\mid u)=P_U(u')$, so $N(R)$ and $D(R)$ are sums with weight $P_U(u)P_U(u')$. All four retention events have the form
\[
R=\{u\in A\}\cap\{u'\in B\}\cap\{h(u')=g(u)\},
\]
where $A$ and $B$ constrain $u$ and $u'$ separately, and the last condition (absent for $R_T$ and $R_C$) links them only through the value $m$ shared by the mediator. Splitting the sums according to this value $m$, we get
\begin{align*}
N(R)&=\sum_m\Bigl[\sum_{u\in A,\,g(u)=m}P_U(u)\Bigr]\Bigl[\sum_{u'\in B,\,h(u')=m}P_U(u')Y(u')\Bigr]\\
&\quad-\sum_m\Bigl[\sum_{u\in A,\,g(u)=m}P_U(u)Y(u)\Bigr]\Bigl[\sum_{u'\in B,\,h(u')=m}P_U(u')\Bigr],\\
D(R)&=\sum_m\Bigl[\sum_{u\in A,\,g(u)=m}P_U(u)\Bigr]\Bigl[\sum_{u'\in B,\,h(u')=m}P_U(u')\Bigr].
\end{align*}
Each bracket is a probability or a probability times a conditional mean. For a set $C$ of states, the first is $\sum_{u\in C}P_U(u)=P(C)$, and for the second, the definition of the conditional expectation gives
\[
\sum_{u\in C}P_U(u)Y(u)=\E\bigl[Y(U)\ind_{C(U)}\bigr]=P(C)\,\frac{\E[Y(U)\ind_{C(U)}]}{P(C)}=P(C)\,\E[Y\mid C].
\]
We now apply this to each effect.

For case (a), $R=R_T=\{X(u)=0,\,X(u')=1\}$ has no link, so the sums factorize without the sum over $m$. Hence
\begin{align*}
N(R_T)&=P(X=0)P(X=1)\bigl(\E[Y\mid X=1]-\E[Y\mid X=0]\bigr),\\
D(R_T)&=P(X=0)P(X=1),
\end{align*}
so that $\mathrm{BTE}=\E[Y\mid X=1]-\E[Y\mid X=0]$.

For case (b), $R=R_D=\{X(u)=0,\,X(u')=1,\,M(u')=M(u)\}$. Here $A=\{X=0\}$, $B=\{X=1\}$, $g(u)=M(u)$, and $h(u')=M(u')$. The brackets are
\begin{gather*}
P(X=0,M=m)\mu_0(m),\quad P(X=1,M=m)\mu_1(m),\\
P(X=0,M=m),\quad P(X=1,M=m).
\end{gather*}
Therefore 
\begin{align*}
N(R_D)&=\sum_m P(X=0,M=m)P(X=1,M=m)\bigl[\mu_1(m)-\mu_0(m)\bigr],\\
D(R_D)&=\sum_m P(X=0,M=m)P(X=1,M=m),
\end{align*}
so that $\mathrm{BDE}=\sum_m w(m)[\mu_1(m)-\mu_0(m)]$ with the weights $w(m)$ of the statement.

For case (c), $R=R_I=\{X(u)=0,\,X(u')=0,\,M(u')=M_1(u)\}$. Here $A=\{X=0\}$, $g(u)=M_1(u)$, $B=\{X=0\}$ and $h(u')=M(u')$. The brackets are
\begin{gather*}
P(X=0,M_1=m)\,\nu(m),\quad P(X=0,M=m)\,\mu_0(m),\\
P(X=0,M_1=m),\quad P(X=0,M=m),
\end{gather*}
where $\sum_{u:X(u)=0,M_1(u)=m}P_U(u)Y(u)=P(X=0,M_1=m)\nu(m)$ by the definition of $\nu$, and $\E[Y\mid X=0,M=m]=\mu_0(m)$. Hence
\begin{align*}
N(R_I)&=\sum_m P(X=0,M_1=m)P(X=0,M=m)\bigl[\mu_0(m)-\nu(m)\bigr],\\
D(R_I)&=\sum_m P(X=0,M_1=m)P(X=0,M=m),
\end{align*}
so that $\mathrm{BIE}=\sum_m v(m)\bigl[\mu_0(m)-\nu(m)\bigr]$ with the weights $v(m)$ of the statement.

For case (d), $R=R_C=\{X(u)=0\}$ does not restrict $u'$, so the sum over $u'$ gives $\E[Y]$ in the numerator and $1$ in the denominator.
Hence
\begin{align*}
N(R_C)&=P(X=0)\bigl(\E[Y]-\E[Y\mid X=0]\bigr),\\
D(R_C)&=P(X=0),
\end{align*}
so that $\mathrm{BCE}=\E[Y]-\E[Y\mid X=0]$.
\end{proof}

The BTE compares two different groups: the individuals who work from home and those who work in the office. The BDE compares them within strata of the observed mediator, and the BCE compares the whole population with the individuals in the office. These three are functions of the observed distribution of $(X,M,Y)$, i.e., associational quantities. The BIE is not associational in general, since $v(m)$ and $\nu(m)$ involve the (unobserved) counterfactual mediator $M_1$ of the factual individual.

\section{Backtracking Population Effects}

In the previous sections, the company terminates contracts and initiates the replacement process: the effects concern the employees with factual treatment $X(u)=0$ (those working in the office),
who are replaced by individuals satisfying some condition. In this section, we consider a different situation. Employees leave the company voluntarily, and the company replaces
them with individuals from the same population that satisfy some conditions. Every employee is then a factual unit, since any employee may leave, and the company chooses
only whom to hire. Each employee stays with probability $s$ and leaves with probability $1-s$, in which case the replacement is a new individual drawn from $P_U$. The conditions on the replacement
are the following retention events:
\begin{align*}
R_{PD}&=\{X(U')=0,\;M(U')=M(U)\},\\
R_{PI}&=\{X(U')=X(U),\;M(U')=M_0(U)\},\\
R_{PT}&=\{X(U')=0\},
\end{align*}
and the backtracking population direct, indirect and total effects are $\mathrm{BPDE}=\E[Y(U)-Y(U')\mid R_{PD}]$, $\mathrm{BPIE}=\E[Y(U)-Y(U')\mid R_{PI}]$ and
$\mathrm{BPTE}=\E[Y(U)-Y(U')\mid R_{PT}]$. Employees who stay ($u'=u$) are retained when they satisfy the condition, and they contribute zero. Note the contrast $Y(U)-Y(U')$, which is the opposite of that in Section~\ref{sec:preliminaries}. Therefore, the effects are the average difference between the productivity of the employee who left and that of the replacement when the replacement works in the office (BPTE), when the replacement works in the office and collaborates with colleagues as much as the employee who left (BPDE), or when the replacement has the same work arrangement as the employee who left and
collaborates as that employee would have in the office (BPIE). These effects are the backtracking counterparts of the population intervention effects \cite{fulcher2020robust}.

\begin{proposition}\label{pro:popdil}
Under distribution~\eqref{eq:kernel}, let $\mathrm{BPDE}_s$, $\mathrm{BPIE}_s$ and $\mathrm{BPTE}_s$ denote the population effects
for stability $s$. Let $N_0(R)$ and $D_0(R)$ be defined as in Section~\ref{sec:stability}, with the contrast $Y(u)-Y(u')$. Then
\begin{enumerate}[label=(\alph*)]
\item $\mathrm{BPDE}_s=\frac{(1-s)N_0(R_{PD})}{s\,P(X=0)+(1-s)D_0(R_{PD})}$,
\item $\mathrm{BPIE}_s=\frac{(1-s)N_0(R_{PI})}{s\,P(M=M_0)+(1-s)D_0(R_{PI})}$,
\item $\mathrm{BPTE}_s=(1-s)\,\mathrm{BPTE}_0$, where $P(M=M_0)=P(X=0)+P(X=1,M_0=M_1)$.
\end{enumerate}
\end{proposition}

\begin{proof}
Let $R$ be a retention event. Repeating the reasoning in the first two paragraphs of the proof of Proposition~\ref{pro:s} holds for $g(u,u')=[Y(u)-Y(u')]\ind_{R(u,u')}$ and $g(u,u')=\ind_{R(u,u')}$ yields $N_s(R)/D_s(R)=(1-s)N_0(R)\big/\bigl(s\,\delta(R)+(1-s)D_0(R)\bigr)$.

Let $\delta(R)=P_U\{u: (u,u)\in R\}$. On the diagonal, $M(U')=M(U)$ holds trivially, so $R_{PD}$ and $R_{PT}$ reduce to $\{X(U)=0\}$, and $R_{PI}$ reduces to $\{M(U)=M_0(U)\}$.
Hence $\delta(R_{PD})=P(X=0)$, which gives case~(a), and $\delta(R_{PI})=P(M=M_0)$, which gives case~(b). For case~(c), $\delta(R_{PT})=P(X=0)$. In addition, $R_{PT}=\{X(U')=0\}$ does not restrict $u$, so $D_0(R_{PT})=P(X=0)$ as well. Then $D_s(R_{PT})=s\,P(X=0)+(1-s)P(X=0)=P(X=0)$ does not depend on $s$, and $\mathrm{BPTE}_s=(1-s)N_0(R_{PT})/P(X=0)=(1-s)\,\mathrm{BPTE}_0$.
\end{proof}

Note that the kept individuals may now be retained. So, in contrast with the effects in Proposition \ref{pro:s}, all population effects depend on $s$.

\begin{proposition}\label{pro:pop}
Let $s=0$, and denote $\mu_x(m)=\E[Y\mid X=x,M=m]$ and $\nu_x(m)=\E[Y\mid X=x,M_0=m]$. Then
\begin{enumerate}[label=(\alph*)]
\item $\mathrm{BPTE}=\E[Y]-\E[Y\mid X=0]$,
\item $\mathrm{BPDE}=\sum_m \rho(m)\bigl[\E[Y\mid M=m]-\mu_0(m)\bigr]$,
\item $\mathrm{BPIE}=\sum_m \kappa(m)\bigl[\nu_1(m)-\mu_1(m)\bigr]$,
\end{enumerate}
with weights
\begin{align*}
\rho(m)&=\frac{P(M=m)\,P(X=0,M=m)}{\sum_{m'}P(M=m')\,P(X=0,M=m')},\\
\kappa(m)&=\frac{P(X=1,M_0=m)\,P(X=1,M=m)}{\sum_{x',m'}P(X=x',M_0=m')\,P(X=x',M=m')}.
\end{align*}
\end{proposition}

\begin{proof}
For $s=0$, the proof proceeds as that of Proposition~\ref{pro:assoc}: the retention events have the form $R=\{u\in A\}\cap\{u'\in B\}\cap\{h(u')=g(u)\}$, so the sums in $N(R)$ and $D(R)$ factorize into brackets, each a probability or a probability times a conditional mean, but now with the contrast $Y(u)-Y(u')$, so that the two terms of the numerator swap signs.

For $R_{PT}=\{X(u')=0\}$, $A$ is the whole space, $B=\{X=0\}$, and there is no link. The sum over $u$ gives $\E[Y]$ in the numerator and $1$ in the denominator. Hence $N(R_{PT})=P(X=0)\bigl(\E[Y]-\E[Y\mid X=0]\bigr)$ and $D(R_{PT})=P(X=0)$.

For $R_{PD}=\{X(u')=0,\,M(u')=M(u)\}$, $A$ is the whole space, $g(u)=M(u)$, $B=\{X=0\}$ and $h(u')=M(u')$. The brackets are $P(M=m)\,\E[Y\mid M=m]$, $P(X=0,M=m)$, $P(M=m)$ and $P(X=0,M=m)\,\mu_0(m)$. Hence
\begin{align*}
N(R_{PD})&=\sum_m P(M=m)P(X=0,M=m)\bigl[\E[Y\mid M=m]-\mu_0(m)\bigr],\\
D(R_{PD})&=\sum_m P(M=m)P(X=0,M=m).
\end{align*}

For $R_{PI}=\{X(u')=X(u),\,M(u')=M_0(u)\}$, the link is over the pair $(x,m)$: for each $x$, $A=\{X=x\}$, $g(u)=M_0(u)$, $B=\{X=x\}$ and $h(u')=M(u')$. The brackets are $P(X=x,M_0=m)\,\nu_x(m)$, $P(X=x,M=m)$, $P(X=x,M_0=m)$ and $P(X=x,M=m)\,\mu_x(m)$. Hence
\begin{align*}
N(R_{PI})&=\sum_{x,m}P(X=x,M_0=m)P(X=x,M=m)\bigl[\nu_x(m)-\mu_x(m)\bigr],\\
D(R_{PI})&=\sum_{x,m}P(X=x,M_0=m)P(X=x,M=m).
\end{align*}
For $x=0$, $M_0=M$ on $\{X=0\}$, so $\nu_0(m)=\mu_0(m)$ and the terms of $N(R_{PI})$ with $x=0$ vanish.
\end{proof}

BPTE and BPDE are associational: they involve only the observed variables $X$, $M$ and $Y$. BPIE is not, because $\nu_1(m)$ and $\kappa(m)$ involve the (unobserved) potential mediator $M_0$
of treated individuals. Note also that the BPTE coincides with the BCE for every $s$.

\section{Sensitivity Analysis of the Stability Parameter}
\label{sec:sens}

The stability parameter $s$ is often unknown or a policy choice, so it is natural to study how effects vary with it. We do so in this section for all the effects but the BDE and BTE which, as shown in Proposition~\ref{pro:s}, do not depend on $s$. Note however that the number of retained pairs in the BDE and BTE is proportional to $1-s$.

By the proof of Proposition~\ref{pro:s}, every effect considered has the form
\begin{equation}\label{eq:f}
f(s)=\frac{(1-s)\,N}{s\,\delta+(1-s)\,D},
\end{equation}
where $N=N_0(R)$, $D=D_0(R)$ and $\delta=\delta(R)=P_U\{u: (u,u)\in R\}$ for the retention event $R$ of the effect.

\begin{proposition}\label{pro:sens}
Let $f$ be as in~\eqref{eq:f}, with $D>0$ and $\delta>0$. If $N\neq 0$, then $f$ is strictly monotone, it never changes sign, $f(s)\to 0$ as $s\to 1$, and $|f|$ is strictly decreasing.
\end{proposition}

\begin{proof}
The denominator of~\eqref{eq:f} is positive for $s\in[0,1)$ because $D>0$ and $\delta>0$. Differentiating,
\[
f'(s)=-\frac{N\,\delta}{\bigl(s\,\delta+(1-s)\,D)^2}.
\]
Since $\delta>0$, $f'$ has the constant sign of $-N$. Since $N\neq0$, $f$ is strictly monotone. The numerator $(1-s)N$ of $f$ has the sign of $N$ and the denominator is positive, so $f$ never changes sign. Since $f(s)=(1-s)N/\bigl((1-s)D+s\delta\bigr)\to 0$ as $s\to1$, $|f|$ is strictly decreasing to $0$.
\end{proof}

Hence the conclusion about the direction of an effect is robust to $s$: it never changes sign. Only its magnitude depends on $s$. Moreover, the sensitivity analysis can be turned into a decision rule as follows. Suppose $N>0$ (otherwise, reverse the sign of the contrast), and that we want the effect to be at least $\tau$, with $0<\tau<N/D$. Since $f$ is strictly decreasing, $f(s)\ge\tau$ if and only if $s\le s^*$, where solving $(1-s)\,|N|=\tau\bigl(s\,\delta+(1-s)\,D\bigr)$ gives
\[
s^*=\frac{N-\tau D}{N+\tau(\delta-D)}\in(0,1).
\]
Thus, in our running examples, at most a fraction $s^*$ of the workforce can be kept for the effect to remain at least $\tau$, or, equivalently, at least a fraction $1-s^*$ must be replaced.

\section{Conclusions}

Backtracking effects are usually motivated by how individuals respond to changed circumstances. For the backtracking conditional distribution studied here, the new
circumstances carry no information about the old ones, so the change is better described as the replacement of the individual than
as a response by the same individual. The two readings answer different, complementary questions.

We have taken the replacement population to be $P_U$. If the new individuals are drawn from a distribution $T\neq P_U$, so that $\PBT(u'\mid u)=s\ind_{\{u'=u\}}+(1-s)T(u')$,
the marginal distribution of $U'$ is a mixture of $P_U$ and $T$, and the backtracking conditional distribution describes a policy that changes the population. The dilution formula~\eqref{eq:f} holds with the
weights $P_U(u)T(u')$, and the associational expressions of Propositions~\ref{pro:assoc} and~\ref{pro:pop} hold with the expectations over $U'$ taken under $T$, e.g.,
$\mathrm{BTE}=\E_T[Y\mid X=1]-\E_{P_U}[Y\mid X=0]$, which compares two different populations. This models, e.g., hiring from a remote-first pool.

An interesting extension is to consider several candidate populations $T_1,\dots,T_K$ to replace from, and to select the best one, e.g., the one with the largest effect.
The stability parameter can then be treated as a sensitivity parameter of the selection, as in Section~\ref{sec:sens}. By the dilution formula, the effects whose
dependence on $s$ is none (BDE and BTE) or a common factor $1-s$ (BCE) rank the populations independently of $s$, whereas, for the effects with a diluting term that varies with the
population (BIE and the population effects), the ranking may change with $s$. We leave this analysis for future work.

\bibliographystyle{plain}
\bibliography{references}

\end{document}